\documentclass[nofootinbib,twocolumn,showpacs,preprintnumbers,pre,aps,superscriptaddress]{revtex4-2}

\usepackage[dvipdfmx]{graphicx}
\usepackage{bm}
\usepackage{amsmath}
\usepackage{amssymb}
\usepackage{mathtools}
\usepackage{newtxtext}
\usepackage{newtxmath}
\usepackage{color}
\usepackage[hidelinks]{hyperref}
\usepackage{tikz}
\usepackage{esint}
\usepackage{float} 
\allowdisplaybreaks[1]

\newcommand{\kb}{k_{\mathrm B}}

\newcommand{\zm}{\zeta_{-}}
\newcommand{\zp}{\zeta_{+}}

\begin{document}

\title{Overdamped information swimmer: A Brownian dimer}

\author{Siyu Wu}
\affiliation{Department of Physics, Wenzhou University, Wenzhou, Zhejiang 325035, China}
\affiliation{Zhejiang Key Laboratory of Soft Matter Biomedical Materials, Wenzhou Institute, University of Chinese Academy of Sciences, 
Wenzhou, Zhejiang 325001, China}

\author{Changhao Li}
\affiliation{College of Energy Engineering and State Key Laboratory of Clean Energy Utilization, Zhejiang University,
Hangzhou, Zhejiang 310003, China}
\affiliation{Joint Research Centre on Medicine, Xiangshan Hospital of Wenzhou Medical University, Ningbo, 
Zhejiang 315700, China}

\author{Shukai Yang}
\affiliation{Department of Physics, Wenzhou University, Wenzhou, Zhejiang 325035, China}
\affiliation{Zhejiang Key Laboratory of Soft Matter Biomedical Materials, Wenzhou Institute, University of Chinese Academy of Sciences, 
Wenzhou, Zhejiang 325001, China}

\author{Mohd Yasir Khan}
\affiliation{South China Advanced Institute for Soft Matter Science and Technology,
School of Emergent Soft Matter, South China University of Technology, Guangzhou 510640, China}

\author{Zhanglin Hou}
\affiliation{Department of Physics, Wenzhou University, Wenzhou, Zhejiang 325035, China}

\author{Kento Yasuda}
\affiliation{Laboratory of Physics, College of Science and Technology, Nihon University, Funabashi, Chiba 274-8501, Japan}

\author{Xinpeng Xu}
\affiliation{Department of Physics and Guangdong Key Laboratory of Materials and Technologies for Energy Conversion,
Guangdong Technion -- Israel Institute of Technology, Shantou, Guangdong 515063, China}
\affiliation{Technion -- Israel Institute of Technology, Haifa 3200003, Israel}

\author{Tiezheng Qian}
\affiliation{Department of Mathematics, Hong Kong University of Science and Technology, Hong Kong, China}

\author{Linli He}
\thanks{Corresponding author: \href{mailto:linlihe@wzu.edu.cn}{linlihe@wzu.edu.cn}}
\affiliation{Department of Physics, Wenzhou University, Wenzhou, Zhejiang 325035, China}

\author{Shigeyuki Komura}
\thanks{Corresponding author: \href{mailto:komura@wiucas.ac.cn}{komura@wiucas.ac.cn}}
\affiliation{Zhejiang Key Laboratory of Soft Matter Biomedical Materials, Wenzhou Institute, University of Chinese Academy of Sciences, 
Wenzhou, Zhejiang 325001, China}

\author{Zhongqiang Xiong}
\thanks{Corresponding author: \href{mailto:zhongqiangxiong@ucas.ac.cn}{zhongqiangxiong@ucas.ac.cn}}
\affiliation{Zhejiang Key Laboratory of Soft Matter Biomedical Materials, Wenzhou Institute, University of Chinese Academy of Sciences, 
Wenzhou, Zhejiang 325001, China}

\begin{abstract}
We consider an overdamped information swimmer consisting of two passive Brownian spheres connected by a harmonic spring. At regular intervals, the displacement of one sphere is measured, and its sign determines the friction coefficient for the next interval, while the friction of the other sphere remains fixed. This feedback generates directed motion without inertia or active forcing by exploiting correlations between the measured displacement and the spring extension. We derive the stationary mean swimming velocity to first order in the friction difference for arbitrary finite observation intervals and find good agreement with Langevin simulations. The swimming direction depends on the sign of the friction difference, and the velocity vanishes in both the short- and long-interval limits, reaching a maximum at an intermediate interval. We further calculate the mutual information between the feedback signal and the spring extension and use it to define an information-based swimming efficiency. 
\end{abstract}

\maketitle

\section{Introduction}

Directed motion can arise from the rectification of fluctuations, as exemplified by Brownian motors \cite{reimann2002,hanggi2009}. Measurement and feedback offer another route to converting thermal fluctuations into work or directed transport \cite{sagawa2010,toyabe2010,abreu2011,parrondo2015,saha2021}. Unlike open-loop driving, feedback protocols are determined by information obtained from the stochastic trajectory itself \cite{sagawa2012}. Studies of feedback ratchets have shown how this approach generates currents and how their performance is influenced by measurement intervals and time delays \cite{cao2004,cao2009,feito2007,craig2008,lopez2008,kim2021,ruizpino2023}. More broadly, information-based control has become an important topic in informational active matter, where information processing can generate directed motion \cite{VanSaders2026,yasuda2026}.

A minimal example is the information swimmer introduced by Huang \emph{et al.} \cite{huang2020}. In their model, the velocity of an inertial Brownian particle is measured periodically, and its friction coefficient is switched accordingly, producing a nonzero mean velocity without an external spatial potential. Inertia plays an essential role: the measured velocity remains correlated with the particle's subsequent motion over the momentum relaxation time. Later, Hou \emph{et al.} extended this approach to an underdamped active Ornstein--Uhlenbeck particle, with feedback acting on either the friction coefficient or the persistence of the active force \cite{hou2025}. These studies raise the question of whether information swimming is also possible in the overdamped regime, where inertia no longer provides such memory.

For a free overdamped Brownian particle, switching its friction coefficient based on past measurements changes the thermal noise amplitude but does not generate a mean drift in the absence of external forces or a potential \cite{gardiner2009}. One possible way to overcome this limitation is to introduce an internal degree of freedom that retains correlations with past fluctuations. To generate directed motion, these correlations must also be coupled to an asymmetric response.

Several mechanisms for directed motion have been studied in Brownian dimers. Active elastic dimers achieve propulsion through extension-dependent damping and nonequilibrium noise \cite{kumar2008,baule2008}. Other mechanisms involve prescribed shape changes combined with direction-dependent friction \cite{wang2021}, or position-dependent friction and heat flow between baths at different temperatures \cite{li2025}. More recently, information feedback has been used to produce negative mobility in an overdamped active--passive dimer under an external force \cite{zhang2026}. These studies motivate the question of whether a dimer can exhibit directed motion in a single thermal bath, without active forcing or prescribed shape changes, using only feedback based on past thermal displacements.

Here we consider two overdamped Brownian spheres connected by a harmonic spring in a single thermal bath. At regular intervals, the sign of the preceding displacement of one sphere determines its friction coefficient during the next interval, while that of the other remains fixed. The measured displacement remains correlated with the spring extension, and feedback uses this correlation to generate directed motion. We derive the stationary swimming velocity to first order in the friction difference for arbitrary finite observation intervals and find good agreement with Langevin simulations. To first order, the velocity changes sign with the friction difference and vanishes for both short and long observation intervals. 
We also calculate the mutual information between the measured displacement sign and the spring extension, and estimate the information-based swimming efficiency.
The optimal observation intervals for swimming speed, mutual information, and efficiency are different.

\section{Model and Feedback Dynamics}
\label{sec:model}

\begin{figure}[tbh]
\includegraphics[width=0.95 \columnwidth]{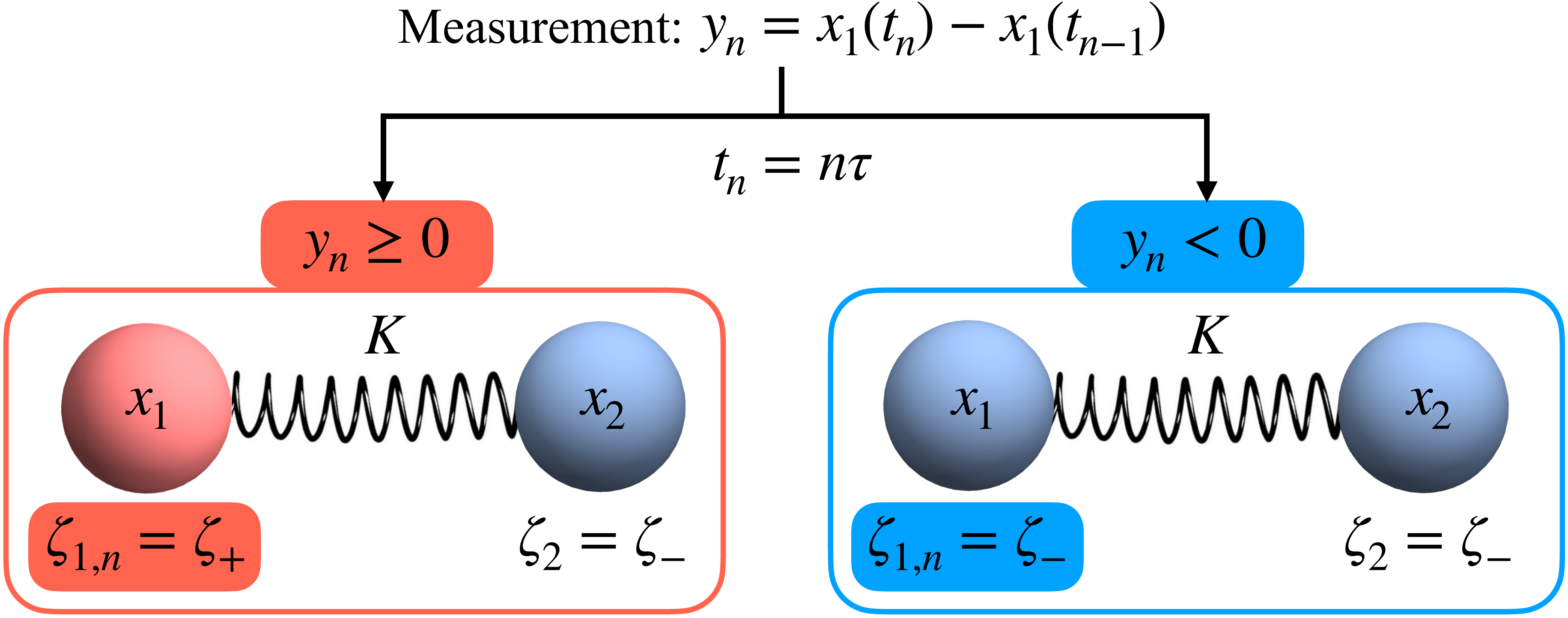}
\caption{Schematic illustration of the overdamped Brownian dimer with displacement-based feedback. Two Brownian spheres at positions $x_1$ and $x_2$ are connected by a harmonic spring with spring constant $K$ and immersed in a thermal bath at temperature $T$. At regular intervals $\tau$, the displacement of sphere 1, $y_n=x_1(t_n)-x_1(t_{n-1})$, is measured at $t_n=n\tau$. The sign of $y_n$ determines the friction coefficient of sphere 1 during the subsequent interval $t_n\leq t<t_{n+1}$: $\zeta_{1,n}=\zp$ for $y_n\geq 0$ and $\zeta_{1,n}=\zm$ for $y_n<0$. The friction coefficient of sphere 2 remains fixed at $\zeta_2=\zm$.}
\label{fig:swimmer}
\end{figure}

We consider a one-dimensional swimmer consisting of two overdamped Brownian spheres connected by a harmonic spring \cite{kumar2008,baule2008,makhnovskii2009,gehlen2009}, as shown in Fig.~\ref{fig:swimmer}. Let $x_1(t)$ and $x_2(t)$ denote the positions of the two spheres, and let $K>0$ be the spring constant. Taking the natural length of the spring to be zero, the elastic energy is given by
\begin{equation}
	U(x_1,x_2)=\frac{K}{2}(x_1-x_2)^2.
\end{equation}
The controller observes sphere 1 at times $t_n=n\tau$ ($n=0,1,2,\ldots$), where $\tau>0$ is the fixed observation and feedback interval \cite{horowitz2010,feito2007}. 
The displacement over the preceding interval is recorded as $y_n=x_1(t_n)-x_1(t_{n-1})$. 
This measured displacement determines the friction coefficient of sphere 1 during the subsequent interval $t_n\leq t<t_{n+1}$, while 
that of sphere 2 remains constant:
\begin{equation} \label{Y_n}
\zeta_{1,n}=\begin{cases}\zp,&y_n\ge0,\\\zm,&y_n<0,\end{cases}\qquad \zeta_2=\zm,
\end{equation}
where $\zp$ and $\zm$ are constant.

During each feedback interval, the dynamics are governed by the following It\^o stochastic differential equations \cite{gardiner2009}:
\begin{align}
\mathrm dx_1 &=-\frac{K}{\zeta_{1,n}}(x_1-x_2)\, \mathrm dt+\sqrt{\frac{2\kb T}{\zeta_{1,n}}}\, \mathrm dW_1, 
\label{Ito_eq1} \\
\mathrm dx_2 &=\frac{K}{\zm}(x_1-x_2)\, \mathrm dt+\sqrt{\frac{2\kb T}{\zm}}\, \mathrm dW_2,
\label{Ito_eq2}
\end{align}
where $\kb T$ is the thermal energy, $W_1$ and $W_2$ are independent Wiener processes, and their increments satisfy $\mathrm dW_i\sim\mathcal{N}(0,\mathrm dt)$ for $i=1,2$, with $\mathcal{N}(0,\mathrm dt)$ denoting the Gaussian distribution with zero mean and variance $\mathrm dt$.
The thermal noise amplitudes depend on the friction coefficients in accordance with the fluctuation-dissipation relation \cite{sekimoto1998,seifert2012}. 
Since the friction coefficients remain fixed during each feedback interval, no additional noise-induced drift arises \cite{lau2007}. 
We neglect hydrodynamic interactions and external forces.

We introduce the characteristic time and length scales $\tau_0=\zm/K$ and $\ell_0=\sqrt{\kb T/K}$, respectively.
Defining the dimensionless time $s=t/\tau_0$, observation interval $\theta=\tau/\tau_0$, geometric center $R=(x_1+x_2)/(2\ell_0)$,
and spring extension $u=(x_1-x_2)/\ell_0$, we rewrite Eqs.~\eqref{Ito_eq1} and \eqref{Ito_eq2} as
\begin{align} 
	\mathrm dR &= \frac{1}{2}\left(1-\alpha_n\right)u \, \mathrm d s +\sqrt{\frac{1}{2}\left(1+\alpha_n\right)}\, \mathrm d W_R, \label{dX} \\
	\mathrm du &= -\left(1+\alpha_n\right)u \, \mathrm d s+\sqrt{2\left(1+\alpha_n\right)}\, \mathrm d W_u, \label{dr}
\end{align}
where $\alpha_n=\zm/\zeta_{1,n}$, and the Wiener increments $\mathrm d W_R$ and $\mathrm d W_u$ each follow the 
Gaussian distribution $\mathcal{N}(0, \mathrm d s)$. 
These increments are generally correlated, with $\langle \mathrm d W_R\,\mathrm d W_u\rangle=[(\alpha_n-1)/(\alpha_n+1)]\,\mathrm d s$. 
They become independent in the equal-friction limit $\alpha_n=1$.

At the observation times $s_n=t_n/\tau_0=n\theta$, we write $R_n=R(s_n)$ and $u_n=u(s_n)$.
For a given initial extension $u_n$ and feedback state $\alpha_n$, integrating Eq.~\eqref{dr} yields the conditional mean extension
\cite{uhlenbeck1930,gardiner2009}
\begin{equation}
\langle u(s)\mid u_n,\alpha_n\rangle
=
u_n e^{-(1+\alpha_n)(s-s_n)},
\end{equation}
where $s_n\leq s<s_{n+1}$.
Integrating Eq.~\eqref{dX} over one feedback
interval, we obtain
\begin{align}
\langle R_{n+1}-R_n\mid u_n,\alpha_n\rangle
& = \frac{1-\alpha_n}{2}
\int_{s_n}^{s_{n+1}} \mathrm d s\,
\langle u(s)\mid u_n,\alpha_n\rangle
\notag\\
& = \frac{1-\alpha_n}{2(1+\alpha_n)}
\left[1-e^{-(1+\alpha_n)\theta}\right]u_n.
\label{displacement}
\end{align}
For a negative measured displacement $y_n<0$, the mean center displacement in Eq.~\eqref{displacement} vanishes because 
$\alpha_n=1$, as follows from Eq.~\eqref{Y_n}. 
For $y_n>0$, we have $\alpha_n=\alpha=\zm/\zp$. 
We also introduce the dimensionless friction contrast $\delta=(\zp-\zm)/\zm=(1-\alpha)/\alpha$ for later use.

We introduce the center and relative displacements over the preceding observation interval as $\xi_n=R_n-R_{n-1}$ and 
$\eta_n=u_n-u_{n-1}$, respectively. 
The measured dimensionless displacement is then given by $y_n/\ell_0=\xi_n+\eta_n/2$, so that the condition $y_n>0$ 
becomes $\xi_n>-\eta_n/2$. 
In the stationary regime, the mean center displacement per cycle is independent of the cycle index, so that
$\langle R_{n+1}-R_n\rangle =\langle R_n-R_{n-1}\rangle =\langle\xi_n\rangle$.
Averaging Eq.~\eqref{displacement} over the stationary joint distribution of $(\eta_n,\xi_n)$, with $\alpha_n$ determined 
by the sign of $y_n$, we obtain the dimensionless stationary mean swimming velocity
$\langle v\rangle =\lim_{n\to\infty}\langle\xi_n\rangle/\theta$ as
\begin{align} \label{swim_velocity}
	\langle v\rangle & = \frac{1}{\theta} \int \mathrm d\eta \int \mathrm d\xi \, P_\delta(\eta,\xi) \xi 
	\notag\\
	&= \frac{1-\alpha}{2\theta(1+\alpha)}\left[1-e^{-(1+\alpha)\theta}\right]\notag\\
	&\quad\times\int_{-\infty}^\infty \mathrm d\eta\int_{-\eta/2}^\infty \mathrm d\xi \, P_\delta(\eta,\xi)\langle u\mid \eta,\xi\rangle_\delta.
\end{align}
Here, $P_\delta(\eta,\xi)$ denotes the stationary joint probability density of the increments $\eta_n$ and $\xi_n$, and 
$\langle u\mid \eta,\xi\rangle_\delta$ is the mean spring extension $u_n$ conditioned on these increments. 
In the stationary state, we omit the cycle index $n$.

\section{Swimming Velocity}
\label{sec:velocity}

To calculate the stationary swimming velocity, we assume a small friction contrast $|\delta|\ll1$ and expand at fixed $\theta>0$. 
Since the prefactor in Eq.~\eqref{swim_velocity} is already of order $\mathcal{O}(\delta)$, the integral can be evaluated at $\delta=0$ 
to obtain the velocity to first order in $\delta$. 
In this limit, both spheres have the same friction coefficient $\zm$, and $\alpha_n=1$. 
We denote averages in this reference system by $\langle\cdots\rangle_0$. 
Here and below, $P_0(\cdot)$ denotes probability distributions in the zero-contrast reference system, with the arguments specifying the corresponding variables. 
As follows from Eqs.~\eqref{dX} and \eqref{dr}, the center and relative motions are independent at zero friction contrast \cite{gardiner2009}. 
Consequently, their displacements $\xi_n$ and $\eta_n$ are statistically independent, and the stationary joint probability density 
factorizes as
\begin{align} \label{P_st}
P_0(\eta,\xi)=P_0(\eta)P_0(\xi).
\end{align}

At zero friction contrast, Eq.~\eqref{dX} reduces to $\mathrm dR=\mathrm d W_R$. 
The center displacement $\xi_n$ is therefore Gaussian, with $\langle\xi_n\rangle_0=0$ and $\langle\xi_n^2\rangle_0=\theta$.
Its probability density is given by
\begin{align} \label{P_chi}
	P_0(\xi)=\frac{1}{\sqrt{2\pi\theta}}\exp \left( -\frac{\xi^2}{2\theta} \right).
\end{align}
At zero friction contrast, Eq.~\eqref{dr} reduces to the Ornstein--Uhlenbeck equation \cite{uhlenbeck1930}
$\mathrm du=-2u\,\mathrm d s+2\,\mathrm d W_u$. 
In the stationary limit $n\to\infty$ at fixed $\theta>0$, we have $\langle u_n u_{n-1}\rangle_0=e^{-2\theta}$ 
and $\langle u_n^2\rangle_0=\langle u_{n-1}^2\rangle_0=1$. 
Using $\eta_n=u_n-u_{n-1}$, we obtain $\langle \eta_n\rangle_0=0$ and $\langle \eta_n^2\rangle_0=2(1-e^{-2\theta})$. 
Since $\eta_n$ is the difference of two jointly Gaussian variables, its stationary probability density is also Gaussian and is given by
\begin{align} \label{P_D}
P_0(\eta)=\frac{1}{2\sqrt{\pi(1-e^{-2\theta})}}\exp \left[ -\frac{\eta^2}{4(1-e^{-2\theta})}\right].
\end{align}

In the stationary reference system, $u_n$ and $\xi_n$ are independent, while $u_n$ and $\eta_n$ are jointly Gaussian with zero means. 
Using $\eta_n=u_n-u_{n-1}$, we obtain $\langle u_n\eta_n\rangle_0=\langle u_n^2\rangle_0-\langle u_n u_{n-1}\rangle_0=1-e^{-2\theta}$. 
Together with $\langle \eta_n^2\rangle_0=2(1-e^{-2\theta})$, this gives the Gaussian conditional mean \cite{gardiner2009}
\begin{equation}
\begin{aligned}
\langle u\mid \eta,\xi\rangle_0 =\langle u\mid \eta\rangle_0 =\frac{\langle u_n\eta_n\rangle_0}
{\langle \eta_n^2\rangle_0}\eta =\frac{\eta}{2}.
\end{aligned}
\label{Mean_r}
\end{equation}

Substituting Eqs.~\eqref{P_st}--\eqref{Mean_r} into Eq.~\eqref{swim_velocity}, we first 
evaluate the Gaussian integral. 
Using
$\eta P_0(\eta)=-2(1-e^{-2\theta})
\partial_\eta P_0(\eta)$
and integrating by parts, we obtain
\begin{align}
&\int_{-\infty}^{\infty}\mathrm d\eta\,
P_0(\eta)\frac{\eta}{2}
\int_{-\eta/2}^{\infty}\mathrm d\xi\,P_0(\xi)
\nonumber \\
&=\frac{1-e^{-2\theta}}{2}
\int_{-\infty}^{\infty}\mathrm d\eta\,
P_0(\eta)\left.P_0(\xi)\right|_{\xi=-\eta/2}
\nonumber \\
&=\frac{1-e^{-2\theta}}
{2\sqrt{\pi(2\theta+1-e^{-2\theta})}}.
\end{align}
The prefactor in Eq.~\eqref{swim_velocity}
is expanded to first order in $\delta$ as
\begin{align}
\frac{1-\alpha}{2\theta(1+\alpha)}
\left[1-e^{-(1+\alpha)\theta}\right]
=\frac{\delta}{4\theta}
(1-e^{-2\theta})+\mathcal{O}(\delta^2).
\end{align}
Combining these results, we obtain the
stationary mean swimming velocity
\begin{equation}
\langle v\rangle
=\frac{\delta(1-e^{-2\theta})^2}
{8\theta\sqrt{\pi(2\theta+1-e^{-2\theta})}}
+\mathcal{O}(\delta^2).
\label{linearvelocity}
\end{equation}
The corresponding dimensional mean swimming velocity is $V= (\ell_0/\tau_0)\langle v\rangle$,
where $\ell_0/\tau_0=\sqrt{Kk_{\rm B}T}/\zm$.
The two factors of $1-e^{-2\theta}$ have different physical origins: one arises from the correlation between the measured
displacement and the spring extension, while the other describes the spring relaxation during the subsequent feedback
interval. 
To first order in $\delta$, the swimming direction is determined by the sign of $\zp-\zm$.

\begin{figure}[tbh]
\includegraphics[width=0.8\columnwidth]{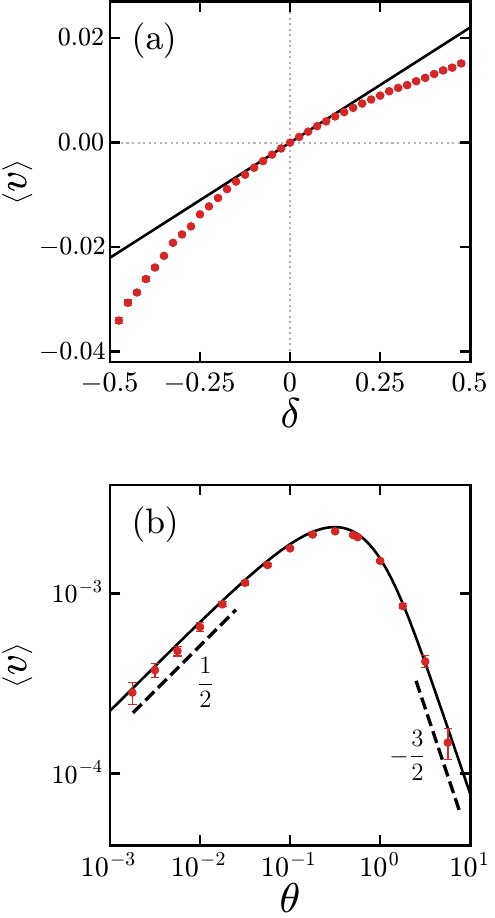}
 \caption{Dimensionless stationary mean swimming velocity $\langle v\rangle$ of the overdamped Brownian dimer. (a) Velocity as a function of the friction contrast $\delta=(\zp-\zm)/\zm$ at a fixed observation interval $\theta=0.5$. (b) Velocity as a function of the dimensionless observation and feedback interval $\theta=\tau/\tau_0$ at a fixed friction contrast $\delta=0.05$. The black solid lines represent the first-order analytical prediction [see Eq.~\eqref{linearvelocity}], 
while the red circles show the results of Langevin simulations. 
The dashed lines in (b) indicate the asymptotic scaling laws $\langle v\rangle\sim\theta^{1/2}$ for $\theta\ll1$ and $\langle v\rangle\sim\theta^{-3/2}$ for $\theta\gg1$.} 
\label{fig:limits}
\end{figure}

For short and long observation intervals, we have $1-e^{-2\theta}\approx 2\theta$ and $1-e^{-2\theta}\approx 1$, respectively. 
The stationary mean swimming velocity to first order in $\delta$ therefore has the following asymptotic forms:
\begin{align}\label{scaling}
\langle v\rangle \approx
\begin{dcases}
\frac{\delta}{4\sqrt{\pi}}\theta^{1/2},
& \theta\ll 1,\\
\frac{\delta}{8\sqrt{2\pi}}\theta^{-3/2},
& \theta\gg 1.
\end{dcases}
\end{align}
The stationary mean swimming velocity vanishes in both the short- and long-interval limits. 
The magnitude of the first-order velocity reaches a maximum at $\theta_v^\ast\approx0.31$, 
where $|\langle v\rangle|\approx0.047|\delta|$.

To test the analytical prediction, we performed numerical simulations of the dimer model.
The overdamped Langevin equations, Eqs.~\eqref{dX} and \eqref{dr}, were integrated
using the Euler--Maruyama method \cite{higham2001,kloeden1992} with a dimensionless time step $\Delta s=10^{-4}$.
For each observation interval $\theta$, we discarded approximately $100/\theta$ initial
feedback cycles to allow equilibration.
The mean swimming velocity was then calculated from the net displacement of the dimer's
geometric center over the subsequent $10^4$ cycles, divided by the corresponding elapsed
time $10^4 \theta$. 
For each parameter set, we simulated 32 independent pairs of trajectories
(64 trajectories in total) using the antithetic variates method \cite{hammersley1956}.

In Fig.~\ref{fig:limits}(a), the analytical expression agrees well with the simulation results for small friction
differences $|\delta|$, confirming the validity of the first-order approximation.
For larger $|\delta|$, deviations become apparent, and the simulation results are no longer antisymmetric
with respect to $\delta=0$.
In particular, the swimming speed is smaller than the first-order prediction for positive $\delta$, whereas
its magnitude is enhanced for negative $\delta$.
These deviations arise from higher-order contributions in $\delta$.

Figure~\ref{fig:limits}(b) shows the dependence of the stationary swimming velocity on the observation-feedback
interval $\theta$.
The simulations reproduce the predicted scaling laws $\langle v\rangle\sim\theta^{1/2}$ and
$\langle v\rangle\sim\theta^{-3/2}$ in the short- and long-interval limits, respectively.
For short intervals, the measured displacement becomes weakly correlated with the spring extension, while
the extension has insufficient time to relax.
For long intervals, the correlation with the spring extension becomes less effective because of the
increasing diffusive fluctuations of the center displacement.
The simulations also confirm the maximum at $\theta_v^\ast \approx0.31$.

\section{Information in Elastic Memory}
\label{sec:elastic_memory}

The swimming velocity derived in Sec.~\ref{sec:velocity}
originates from the correlation between the measured displacement
and the spring extension.
To quantify the information about the spring extension
available to the feedback \cite{sagawa2012,horowitz2010},
we introduce the binary measurement outcome
$B_n=\mathrm{sgn}(y_n)\in\{+1,-1\}$.
We consider the zero-contrast reference system ($\delta=0$),
whose stationary statistics determine the swimming velocity
to first order in $\delta$.
In this system, the equilibrium probability density
of the spring extension $u_n$ is
$\varphi(u)=e^{-u^2/2}/\sqrt{2\pi}$,
and the measurement outcomes have equal probability masses,
$P_0(B=\pm1)=1/2$.
We denote the joint probability distribution of $u_n$ and $B_n$
by $P_0(u,B)$ and the conditional probability density
by $P_0(u\mid B)=P_0(u,B)/P_0(B)=2P_0(u,B)$.
The mutual information $I$ between $u_n$ and $B_n$ is
\begin{align}
I &= \sum_{B=\pm1}\int_{-\infty}^{\infty}\mathrm{d}u\,
P_0(u,B)
\ln\frac{P_0(u,B)}{\varphi(u)P_0(B)}
\notag\\
&= \frac{1}{2}\sum_{B=\pm1}
\int_{-\infty}^{\infty}\mathrm{d}u\,
P_0(u\mid B)
\ln\frac{P_0(u\mid B)}{\varphi(u)}.
\label{mutual_information}
\end{align}

To calculate these probability distributions, we introduce
the normalized measured displacement
$z_n=y_n/\sqrt{\langle y_n^2\rangle_0}$.
In the reference system,
$\langle u_n\rangle_0=\langle z_n\rangle_0=0$
and $\langle u_n^2\rangle_0=\langle z_n^2\rangle_0=1$.
Their correlation coefficient is
$\langle u_n z_n\rangle_0=\rho(\theta)$, where
\begin{equation}
\rho(\theta)=
\frac{1-e^{-2\theta}}
{\sqrt{2(2\theta+1-e^{-2\theta})}}.
\label{info_rho}
\end{equation}
Since $u_n$ and $z_n$ are jointly Gaussian,
their joint probability density is
\begin{equation}
P_0(u,z)=
\frac{1}{2\pi\sqrt{\det\bm{\sigma}}}
\exp\left(
-\frac{1}{2}
\bm{w}^{\mathsf{T}}\bm{\sigma}^{-1}\bm{w}
\right),
\end{equation}
where
\begin{equation}
\bm{w}=
\begin{pmatrix}
u\\z
\end{pmatrix},
\qquad
\bm{\sigma}=
\begin{pmatrix}
1 & \rho\\
\rho & 1
\end{pmatrix}.
\end{equation}
In the above, $\bm{\sigma}$ is the covariance matrix,
$\det\bm{\sigma}=1-\rho^2$ is its determinant,
and the superscript $\mathsf{T}$ denotes the transpose.

\begin{figure}[tbh]
\includegraphics[width=0.8\columnwidth]{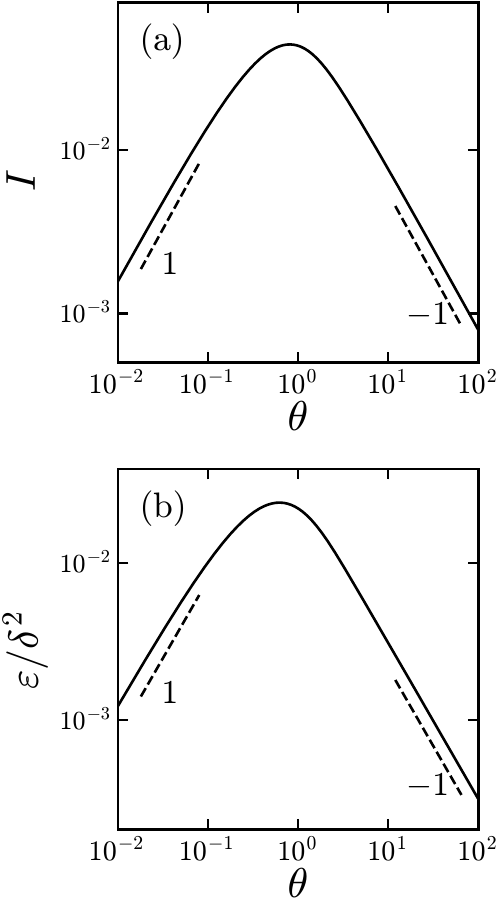}
\caption{
(a) Mutual information $I$ between the spring extension $u_n$
and the binary measurement outcome $B_n=\mathrm{sgn}(y_n)$
in the zero-contrast reference system ($\delta=0$).
(b) Information-based swimming efficiency
$\varepsilon/\delta^2$ to leading order in the friction contrast.
Both quantities are plotted as functions of the dimensionless
observation and feedback interval $\theta=\tau/\tau_0$.
The black solid lines represent the numerical integration
of Eq.~\eqref{info_mutual} in (a) and the approximation in Eq.~\eqref{varepsilon} 
using the full mutual information in (b).
The dashed lines indicate the asymptotic scaling laws
$I(\theta)\sim\theta$ and $\varepsilon/\delta^2\sim\theta$
for $\theta\ll1$, and
$I(\theta)\sim\theta^{-1}$ and
$\varepsilon/\delta^2\sim\theta^{-1}$ for $\theta\gg1$.
}
\label{fig:information}
\end{figure}

Since $B=\mathrm{sgn}(z)$, the joint probability density
$P_0(u,B)$ is obtained by integrating $P_0(u,z)$
over the corresponding range of $z$.
Using the standard Gaussian cumulative distribution function
$\Phi(x)=\int_{-\infty}^x\mathrm{d}t\,\varphi(t)$,
we obtain
\begin{align}
P_0(u,B=+1)
&= \int_0^\infty \mathrm{d}z\,P_0(u,z)
= \varphi(u)\Phi\left(
\frac{\rho u}{\sqrt{1-\rho^2}}
\right),
\label{psi_uB_1}\\
P_0(u,B=-1)
&= \int_{-\infty}^0 \mathrm{d}z\,P_0(u,z)
= \varphi(u)\Phi\left(
-\frac{\rho u}{\sqrt{1-\rho^2}}
\right).
\label{psi_uB_2}
\end{align}
Substituting Eqs.~\eqref{psi_uB_1} and \eqref{psi_uB_2}
into Eq.~\eqref{mutual_information} and using
$\varphi(-u)=\varphi(u)$, we obtain
\cite{cover2006,sagawa2012,parrondo2015,koski2014,ruizpino2023}
\begin{align}
I(\theta)
=2\int_{-\infty}^{\infty}\mathrm{d}u\,
\varphi(u)
\Phi\left(
\frac{\rho u}
{\sqrt{1-\rho^2}}
\right)
\ln\left[
2\Phi\left(
\frac{\rho u}
{\sqrt{1-\rho^2}}
\right)
\right],
\label{info_mutual}
\end{align}
where $\rho(\theta)$ is given by Eq.~\eqref{info_rho}.

The mutual information quantifies the reduction in uncertainty
about the spring extension due to the measurement.
It is an even function of $\rho$ and can be expanded as
$I(\theta)=\rho^2(\theta)/\pi+\rho^4(\theta)/\pi^2
+\mathcal{O}(\rho^6)$.
To leading order,
\begin{equation}
I(\theta)\approx
\frac{(1-e^{-2\theta})^2}
{2\pi(2\theta+1-e^{-2\theta})}.
\label{info_approx}
\end{equation}
This gives $I(\theta)\approx\theta/(2\pi)$ for $\theta\ll1$
and $I(\theta)\approx 1/(4\pi\theta)$ for $\theta\gg1$.
Using Eqs.~\eqref{linearvelocity}, \eqref{info_rho},
and \eqref{info_approx}, the first-order
swimming velocity can be rewritten as
\begin{align}
\langle v\rangle
&=
\frac{\delta(1-e^{-2\theta})}
{4\sqrt{2\pi}\,\theta}\rho(\theta)
+\mathcal{O}(\delta^2)
\\
&\approx
\frac{\delta(1-e^{-2\theta})}
{4\sqrt{2}\,\theta}\sqrt{I(\theta)},
\label{velocityexpression}
\end{align}
where the second line additionally uses the
leading-order approximation
$I(\theta)\approx\rho^2(\theta)/\pi$.
Thus, the swimming velocity depends not only on
the acquired information but also on the subsequent
elastic relaxation and the frequency of feedback updates.

Figure~\ref{fig:information}(a) shows the mutual information $I$
obtained by numerically integrating Eq.~\eqref{info_mutual},
together with the asymptotic scaling laws.
Since $I$ increases monotonically with $\rho^2$,
its maximum occurs at $\theta_I^\ast\approx0.81$.
This differs from the observation interval
$\theta_v^{\ast}\approx0.31$ that maximizes the magnitude
of the first-order swimming velocity
[see Fig.~\ref{fig:limits}(b)].
Hence, maximizing the acquired information does not
necessarily maximize the swimming speed
\cite{lee2018,saha2021}.

The mutual information also has a thermodynamic
interpretation \cite{sagawa2012,parrondo2015}.
For the harmonic spring with energy $U=\kb T u^2/2$,
we consider the nonequilibrium free energy conditioned
on the measurement outcome $B$,
\begin{align}
F_B = \int_{-\infty}^{\infty}\mathrm{d}u\,
P_0(u\mid B)
\left[U+\kb T\ln P_0(u\mid B)\right].
\end{align}
The equilibrium free energy of the spring is
$F_\mathrm{eq}=-\kb T\ln Z$,
where $Z=\int\mathrm{d}u\,e^{-U/(\kb T)}
=\sqrt{2\pi}$.
The average excess free energy due to conditioning
on the measurement outcome is therefore
$\Delta F =\sum_{B}P_0(B)(F_B-F_\mathrm{eq})$ and hence becomes
\cite{esposito2011,kolchinsky2021}
\begin{align}
\Delta F =\frac{\kb T}{2}
\sum_{B=\pm1}\int_{-\infty}^{\infty}\mathrm{d}u\,
P_0(u\mid B)
\ln\frac{P_0(u\mid B)}{\varphi(u)}
=\kb T I(\theta),
\label{info_free_energy}
\end{align}
where $P_0(B)=1/2$ and $\varphi(u)$ is the
equilibrium spring distribution in the
zero-contrast reference system.
When $u$ and $B$ are statistically independent, $P_0(u\mid B)=\varphi(u)$, 
and the excess free energy $\Delta F$ vanishes.
This excess free energy represents the information
available about the spring extension after measurement,
rather than an actual increase in its average energy.
In the swimmer, feedback exploits this information
to rectify the subsequent elastic relaxation
and generate directed motion.

To characterize the swimming efficiency, we follow
the idea of Lighthill's hydrodynamic efficiency
\cite{lighthill1952,golestanian2008}
and introduce the stall force $f$ required to stop the swimmer.
In the zero-contrast limit, the total friction
coefficient of the dimer is $2\zeta_-$.
To leading order in the friction contrast, a weak
opposing force reduces the swimming velocity
by the force divided by $2\zeta_-$.
The stall force is thus
$f=2\zeta_-V +\mathcal{O}(\delta^2)$,
where $V=(\ell_0/\tau_0)\langle v\rangle$
is the swimming velocity given by Eq.~\eqref{linearvelocity}.
We define the information-based swimming efficiency as
\begin{equation}
\varepsilon
=\frac{\tau fV}{\kb T I(\theta)}.
\label{information_efficiency_def}
\end{equation}
Here, $fV$ represents the equivalent power needed
to move the dimer at its swimming velocity,
rather than the work extracted at stall.
Using Eq.~\eqref{linearvelocity}, we obtain
\begin{align}
\varepsilon
&=\frac{\delta^2(1-e^{-2\theta})^4}
{32\pi\theta(2\theta+1-e^{-2\theta})I(\theta)}
+\mathcal{O}(\delta^3)
\label{varepsilon} \\
&\approx
\frac{\delta^2(1-e^{-2\theta})^2}{16\theta},
\label{information_efficiency}
\end{align}
where the second line uses the leading-order
approximation in Eq.~\eqref{info_approx}.
Figure~\ref{fig:information}(b) shows the information-based swimming efficiency 
$\varepsilon/\delta^2$ in Eq.~\eqref{varepsilon} calculated using the full mutual information
in Eq.~\eqref{info_mutual}.
The efficiency reaches a maximum at
$\theta_{\varepsilon}^{\ast}\approx 0.62$,
which differs from the optimal intervals for
swimming speed and mutual information.
The asymptotic forms are
$\varepsilon/\delta^2\approx\theta/4$
for $\theta\ll 1$ and
$\varepsilon/\delta^2\approx 1/(16\theta)$
for $\theta\gg 1$.
The above efficiency characterizes swimming performance
relative to the information free energy, rather than
the overall thermodynamic efficiency of the feedback system.

\section{Summary and discussion}
\label{sec:summary}

We studied an overdamped Brownian dimer in which displacement-based feedback generates directed motion without inertia or active forcing. We derived the stationary mean swimming velocity to first order in the friction difference for arbitrary finite observation intervals, in good agreement with Langevin simulations. The motion arises from correlations between the measured displacement and the spring extension, which are exploited by switching the friction coefficient during subsequent spring relaxation. The velocity vanishes in both the short- and long-interval limits and reaches a maximum at an intermediate interval. We also calculated the mutual information between the measured displacement sign and the spring extension and related it to the associated excess nonequilibrium free energy. Using this information free energy, we introduced an information-based swimming efficiency.

Muruga et al.~\cite{Muruga2026} experimentally showed that information stored in hidden degrees of freedom of a viscoelastic environment can be used to extract work. Using two position measurements separated by a time delay, they demonstrated that information about the past motion can be recovered from environmental memory and used to enhance work extraction. The essential mechanism is closely related to ours. In both cases, the motion of an observed particle is correlated with a hidden degree of freedom that relaxes over a finite time, and feedback makes use of this correlation. The main difference lies in how the memory is stored and used. Muruga et al. exploit the memory of a viscoelastic environment to extract work by moving an optical trap, whereas our model uses the internal spring extension to generate directed motion through friction switching.

Our overdamped swimmer can be compared with the inertial information swimmer~\cite{huang2020}. 
Both models generate directed motion through correlations retained by a relaxing degree of freedom: the particle velocity in the inertial model and the spring extension in our dimer. However, their dependence on the observation interval differs qualitatively. In the inertial model, the stationary velocity measured at feedback times remains finite as $\tau\to0$ and decays exponentially for large $\tau$~\cite{yasuda2026}. The short-time and overdamped limits do not commute in this model because of the finite momentum relaxation time~\cite{wang2026inertia}. In contrast, our swimming velocity vanishes as $\theta^{1/2}$ and $\theta^{-3/2}$ in the short- and long-interval limits, respectively. Although the two models consider different velocity observables, the short-time distinction persists even when the inertial velocity is averaged over each feedback interval.

The feedback protocol can also be applied to both spheres,
with each friction coefficient determined by the sign of
the corresponding sphere's preceding displacement.
To first order in the friction contrast, the two contributions
are equal and additive, doubling the swimming velocity.
Like the two-sphere swimmer of Wang \emph{et al.}~\cite{wang2021},
our model rectifies internal motion through frictional
asymmetry \cite{norden2001,makhnovskii2009,gehlen2009}.
Wang \emph{et al.} prescribe periodic shape changes
with instantaneous velocity-dependent friction,
whereas our dimer undergoes spontaneous thermal fluctuations
and switches friction based on preceding displacement measurements.

Several directions remain open for future work.
A complete thermodynamic description would require
quantifying the energetic costs of measurement and
friction switching.
Further extensions include measurement errors
\cite{sagawa2012,horowitz2010} and nonlinear elastic
interactions \cite{makhnovskii2014}, which may modify
the feedback-induced propulsion. Moreover, the informational Onsager-Machlup principle
\cite{yasuda2026,yasuda2024} could be applied to obtain the
cumulant generating function of the center displacement,
extending the present analysis to the effective diffusion
coefficient and higher-order fluctuations.
The effective mobility could be determined independently
from the response to a weak external force.
Comparing these quantities would test the Einstein
relation for the long-time coarse-grained dynamics
under information feedback.

\begin{acknowledgements}
K.Y.\ acknowledges the support by the JSPS KAKENHI for Grant-in-Aid for Early-Career Scientists (Grant No.\ 25K17357). 
T.Q. is partially supported by the Hong Kong RGC General Research Fund (No.\ 16302525).
S.K.\ acknowledges the support by the National Natural Science Foundation of China (Grant No.\ 12274098) and 
by the Zhejiang Key Laboratory of Soft Matter Biomedical Materials (2025ZY01036 and 2025E10072).
Z.X.\ acknowledges the National Natural Science Foundation of China (Grant Nos.\ 22403021, 12247174).
This work was supported by the JSPS Core-to-Core Program ``Advanced core-to-core network for the physics of self-organizing active matter" (JPJSCCA20230002).
S.W. and C.L. contributed equally to this work.
\end{acknowledgements}


\end{document}